\documentclass[conference]{IEEEtran}
\usepackage[T1]{fontenc}
\usepackage[utf8]{inputenc}
\usepackage{cite}
\usepackage{amsmath}
\usepackage{graphicx}
\usepackage{booktabs}
\usepackage{multirow}
\usepackage{array}
\usepackage{url}
\usepackage{tikz}
\usetikzlibrary{positioning,arrows.meta,calc}
\usepackage{pgfplots}
\pgfplotsset{compat=1.17}

\newif\ifblind
\blindtrue

\newcommand{\sysname}{KAVACH}

\ifblind
  \newcommand{\labcore}{an Open5GS-derived laboratory core operated by another team}
\else
  \newcommand{\labcore}{the IIT Bombay TPH 5GCN core, an Open5GS-derived build operated by another team}
\fi

\tikzset{
  blk/.style={draw, rounded corners=1.5pt, align=center, font=\scriptsize, inner sep=2.5pt, fill=white},
  core/.style={blk, fill=gray!12, draw=gray!60!black},
  kav/.style={blk, fill=blue!8, draw=blue!50!black},
  arr/.style={-{Latex[length=1.6mm]}, semithick},
  lab/.style={font=\tiny, inner sep=1pt},
}

\begin{document}

\title{Securing Private 5G: Subscriber-Attributed Threat Detection
and Response in Public Network Integrated Non-Public Networks}

\author{
\IEEEauthorblockN{Rahul, Ayush Kant, Chandan Mishra, Manjesh K. Hanawal}
\IEEEauthorblockA{Indian Institute of Technology Bombay, Mumbai, India}
}

\maketitle

\begin{abstract}
Security in private 5G networks is a challenge, as enterprises may lack the tools that public network operators use to monitor and respond to attacks. In 5G networks, user traffic is GTP-U-tunneled and a UE's address identifies a subscriber only for a single PDU session, and payloads are encrypted. This makes it hard to associate a UE with any attack. We present \sysname{}, that acts as a plug and play in the 5G core. It meters flows inside the UPF's network namespace after decapsulation, attributes every flow to an IMSI by querying the operator's NEF and BSF as an authenticated application function. Four metadata-only detectors are fused into a single alert, and a ReAct agent proposes throttles and blocks that a policy, held outside the model, must approve before they are applied and verified on the UPF. We evaluate \sysname{} on a core operated by another team, with an srsRAN gNB and commercial Android handsets, over seven weeks of operation. Over 10.6 days of the final configuration, 96.4\% of the probe's 120,248 flows were attributed to an IMSI. Replaying 298,751 logged flows through the deployed build, the pipeline flagged 96.4\% of the flows in eight real port scans launched from handsets, alerting within the first 25 probes of each scan, with a false-positive rate of 0.92\% on 104,257 benign handset flows. In a virtual-interface benchmark on the same host, the native meter lost no packets up to 511\,kpps, a rate at which a tshark-based probe lost 97\%. 
\end{abstract}


\section{Introduction}

The IMT-2030 cellular generation objectives extend to ubiquitous connectivity, AI and communication, integrated sensing and communication, sustainability, connecting the unconnected, ubiquitous intelligence, and security/resilience. In this context, Mobile User Equipment (UE) observability and the mapping of their IP to IMSI play a vital role while they are connected to core networks to address their service requirements. The deployment of private 5G networks is rapidly increasing in ports, organizations, manufacturing factories, and logistics environments, providing site owners with dedicated, full control over radio planning and allowing them to dimension cells specifically for the vertical's needs. Such networks are deployed for coverage and latency that a public operator cannot guarantee with the same flexibility. The organization thereby inherits a mobile operator's security duties, usually with an enterprise IT team and enterprise-grade tools. Three properties of the 5G user plane leave those tools nearly blind.

First, between the gNB and the User Plane Function (UPF), every user packet travels inside a GTP-U tunnel on UDP port 2152, so a sensor on N3 sees only tunnel endpoints. Some sensors can decapsulate GTP-U~\cite{zeek}, but decapsulation does not reveal who sent a packet. Second, the SMF assigns a UE its address when a PDU session starts and reclaims it at release, so on a small pool the same address belongs to a different SIM minutes later. The stable identity, the IMSI, exists only in the control plane, so an alert such as ``10.45.0.7 scanned the subnet'' has no owner. Third, TLS~1.3 and QUIC leave signature engines little to match. What survives is metadata: packet sizes, timing, the Server Name Indication (SNI), and the ClientHello parameters that JA3~\cite{ja3} and JA4~\cite{ja4} summarize.

\sysname{} addresses all three and then acts on what it finds. This paper makes four contributions:

\begin{enumerate}
  \item \emph{Fail-closed IP-to-IMSI attribution through standard 3GPP interfaces.} An application-function (AF) client resolves each UE address through the operator's NEF and BSF on a core that enforces mutual TLS and OAuth2 on every call. Flows that cannot be attributed are dropped before any model sees them (Section~\ref{sec:attrib}).
  \item \emph{Data collection inside the UPF without modifying the core.} A probe shares the UPF's network namespace and meters packets after decapsulation with a bounded native flow meter, which also serves as the enforcement point (Section~\ref{sec:capture}).
  \item \emph{Four complementary metadata-only detectors, evaluated on live traffic.} We replay seven weeks of flows from commercial handsets on an Open5GS-derived core through the deployed build, including real port scans launched from the handsets over the radio (Sections~\ref{sec:detect} and~\ref{sec:results}).
  \item \emph{A ReAct agent whose enforcement authority is held outside the model.} Budgets, thresholds, and protected ranges live in a policy the model cannot change, which bounds what a confused or prompt-injected model can do (Section~\ref{sec:agent}).
\end{enumerate}

\noindent We report where the system fails as well as where it works.

\section{Background and Related Work}

\emph{5G reference points:} In 3GPP TS~23.501~\cite{ts23501}, N3 carries GTP-U from the gNB to the UPF, N6 connects the UPF to the data network, and N4 carries PFCP~\cite{ts29244} from the SMF to the UPF. A PFCP Session Establishment Request may carry the subscriber's SUPI in an optional User~ID element. free5GC~\cite{free5gc} fills it; Open5GS~\cite{open5gs} does not for 5G sessions. The BSF stores the binding between a UE address and its PDU session~\cite{ts29521}, and the PCF accepts AF policy requests over \texttt{Npcf\_PolicyAuthorization}~\cite{ts29514}. TS~29.510~\cite{ts29510} and TS~33.501~\cite{ts33501} specify OAuth2 token access and the client-credentials assertion required when SBI calls pass through an SCP.

\emph{Detection in 5G cores:} Akem and Fiore~\cite{akem} run a decision tree inside a P4-programmable UPF to classify floods and scans per packet. 5GCIDS~\cite{5gcids} detects denial-of-service attacks on PFCP, that is, on the N4 control plane rather than on user traffic. The Network Data Analytics Function (NWDAF)~\cite{ts23288} is 3GPP's own analytics framework. Shafiei Ardestani \emph{et al.}~\cite{nwdaf} extend the Open5GS UPF and SMF so that an NWDAF can detect bots from user-plane telemetry and release the offending PDU session. \sysname{} differs from all three in three ways. It requires no change to the core's code or configuration. It names the subscriber through the standard exposure path before scoring any flow. Its automated response is bounded by an explicit policy and verified after enforcement.

\emph{Traffic classification and anomaly detection:} Deep Packet~\cite{deeppacket} recovered applications from encrypted payload bytes. FS-Net~\cite{fsnet} classified flows from packet-length sequences, the kind of input our application classifier reads. Kitsune~\cite{kitsune} established autoencoder ensembles for online intrusion detection, and we pair such an ensemble with an XGBoost~\cite{xgboost} family classifier. CIC-IDS2017/2018~\cite{cicids} and UNSW-NB15~\cite{unsw} are the common flow datasets, and 5G-NIDD~\cite{5gnidd} was captured on a real 5G testbed. Arp \emph{et al.}~\cite{arp} catalog pitfalls of machine learning in security, and we follow their checklist when labeling and replaying our data.

\emph{Language-model agents:} ReAct~\cite{react} interleaves a model's reasoning with tool calls. An agent that reads attacker-influenced data is exposed to indirect prompt injection~\cite{greshake}, which motivates keeping enforcement authority outside the model.

\section{Threat Model and Scope}
\label{sec:threat}
\emph{Adversary:} We consider a compromised or malicious device that holds a valid SIM on the private network, such as an IoT sensor, a handset, or a gateway. It may scan, brute-force services, flood hosts, or beacon to a command-and-control (C2) server, targeting other UEs, the data network, or the Internet. It controls its own traffic, including timing, payload sizes, and ClientHello fields such as the SNI.

\emph{Trusted:} The 5G core, the RAN, SIM provisioning, and the \sysname{} host, which holds one operator-issued AF certificate.

\emph{Out of scope:} Attacks on the RAN or on control-plane signaling (addressed by work such as~\cite{5gcids}), compromise of the core, evasion by an adversary who knows the models, and poisoning of the per-subscriber baseline beyond the quarantine rule of Section~\ref{sec:detect}.

\emph{Goal:} Detect these behaviors, attribute them to the IMSI within seconds, and contain the device without modifying the core.
\section{System Design}
\label{sec:design}
\begin{figure}[t]
\centering
\resizebox{\columnwidth}{!}{%
\begin{tikzpicture}
  \node[core, minimum width=9mm] (ue) at (0,0) {UE};
  \node[core, minimum width=9mm] (gnb) at (1.6,0) {gNB};
  \node[core, text width=15mm] (upf) at (4.3,0) {UPF\\\texttt{ogstun}};
  \node[core, text width=11mm] (dn) at (6.8,0) {Data\\network};
  \node[core, text width=32mm] (cp) at (4.3,1.45) {SMF, SCP, NRF,\\NEF, BSF, PCF};
  \node[kav, text width=26mm] (probe) at (4.3,-1.6) {\textbf{probe} (UPF namespace)\\flow meter, PFCP listener,\\iptables / tc};
  \node[kav, text width=26mm] (be) at (4.3,-3.3) {\textbf{backend}\\attribution gate, detectors,\\fusion, ReAct agent};
  \node[kav, text width=17mm] (af) at (7.3,-3.3) {\textbf{AF client}\\IP$\to$IMSI,\\Npcf requests};
  \draw[arr] (ue) -- node[lab, above]{Uu} (gnb);
  \draw[arr] (gnb) -- node[lab, above]{N3 (GTP-U)} (upf);
  \draw[arr] (upf) -- node[lab, above]{N6} (dn);
  \draw[arr, dashed] (cp) -- node[lab, right]{N4} (upf);
  \draw[arr] (upf) -- node[lab, right]{inner IP packets} (probe);
  \draw[arr] ([xshift=-5mm]probe.south) -- node[lab, left]{flow records} ([xshift=-5mm]be.north);
  \draw[arr, very thick, red!70!black] ([xshift=5mm]be.north) -- node[lab, right]{block / throttle} ([xshift=5mm]probe.south);
  \draw[arr, <->] (be) -- (af);
  \draw[arr, dashed, <->] (af.east) -- ++(0.25,0) |- node[lab, pos=0.22, left, align=right]{SBI via SCP\\(mTLS, OAuth2)} (cp.east);
\end{tikzpicture}}
\caption{System architecture. Gray: unmodified core; blue: \sysname{}. Dashed arrows are 3GPP signaling through the SCP. The thick arrow is the enforcement path on the UPF.}
\label{fig:path}
\end{figure}
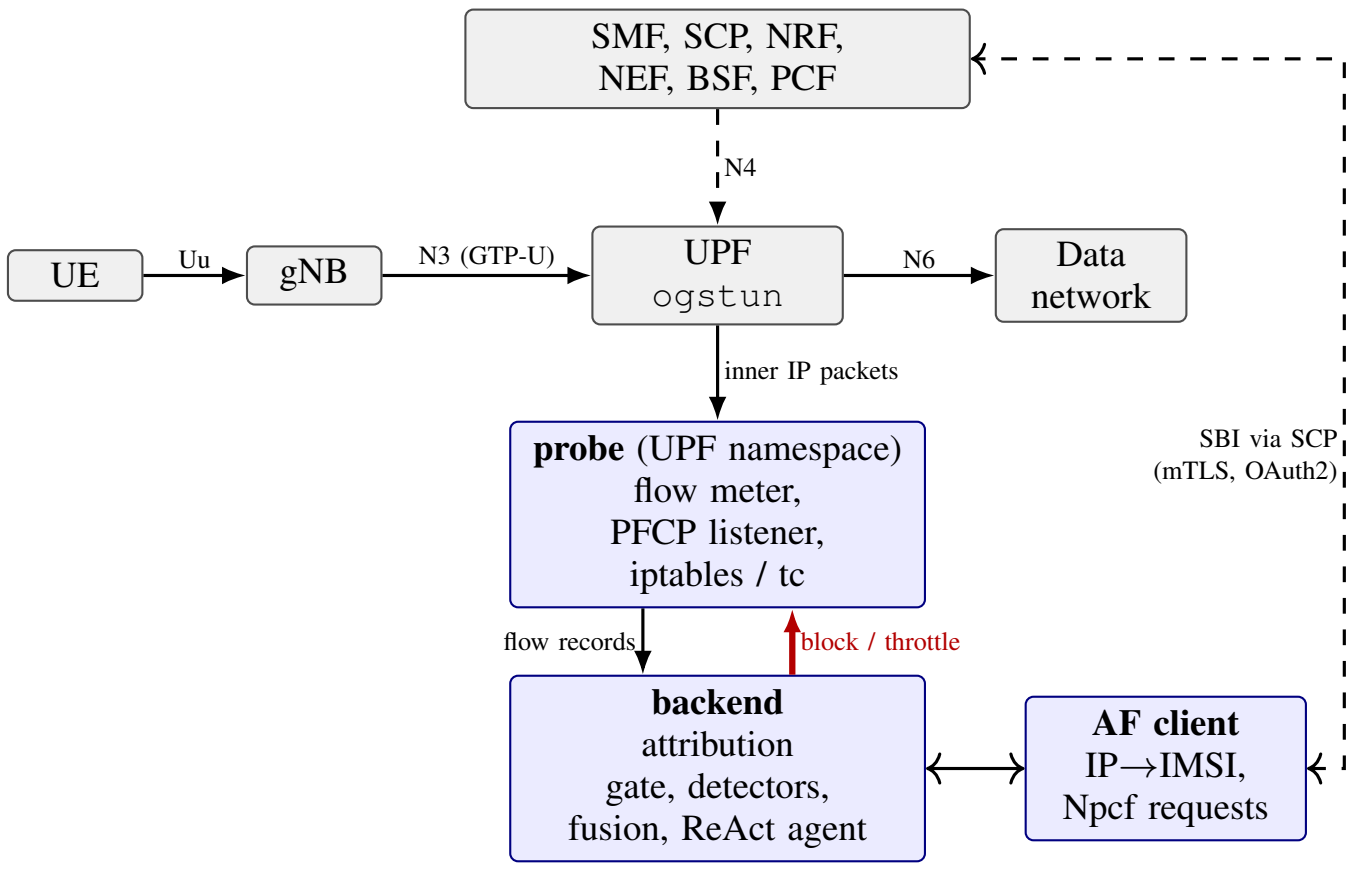

\sysname{} runs as a few containers on the core's own Docker network (Fig.~\ref{fig:path}); the core's code, configuration, and certificates are untouched. The probe in the UPF meters each flow; the backend asks the AF client which IMSI owns the UE address and drops the flow if none does; the detectors produce one alert; and for high and critical alerts the agent may ask the probe to throttle or block the subscriber.

\subsection{Data collection inside the UPF}
\label{sec:capture}

Inside the UPF, the core removes GTP-U and writes the inner packet to a TUN device (\texttt{ogstun} on Open5GS, \texttt{upfgtp} on free5GC) before routing it to N6. A container started with \texttt{network\_mode: container:upf} and the \texttt{NET\_RAW} and \texttt{NET\_ADMIN} capabilities sees that device. It reads plain IP with real UE addresses before the UPF's NAT rewrites them, and needs no mirror port. The same namespace lets the probe install \texttt{iptables} and \texttt{tc} rules, so the capture point is also the enforcement point.

The flow meter is a single C11 process with no dependencies beyond libc. Frames arrive on an \texttt{AF\_PACKET} \texttt{TPACKET\_V3} memory-mapped ring, bound to \texttt{ETH\_P\_ALL} so that the transmit side of the TUN device, which carries all downlink traffic, is also seen. A BPF filter truncates frames to 2,048 bytes, optional \texttt{PACKET\_FANOUT\_HASH} gives each thread its own ring and lock-free flow table, and the parser extracts SNI, JA3, and JA4 from ClientHellos, including those spanning TCP segments. The flow table is bounded at 262,144 flows and evicts the least recently updated flow when full, so memory is fixed by construction. A flow closes after a 5\,s idle timeout (30\,s active timeout) and is emitted as one JSON record carrying the five-tuple, counts, the first 15 packet sizes and inter-arrival times (IATs), and the TLS fingerprints. The backend derives 20 flow features from them (size and timing moments, IAT uniformity, SYN ratio, counts, rates, duration, port). Twenty differential tests match the records field by field against a reference Python aggregator (5,664 identical flows from a 20,001-packet capture).

\subsection{IP-to-IMSI attribution}
\label{sec:attrib}

Addresses are reused within minutes, so an alert, baseline, or block keyed on an address will eventually concern the wrong person; every later stage of \sysname{} is keyed on the IMSI.

On free5GC, a passive PFCP listener learns every binding within a second, because the establishment request carries the SUPI. On the Open5GS-derived lab core, the same message carries the UE address but no User~ID, and the core's UDSF and BSF answer an AF directly with HTTP~401. \sysname{} therefore uses the standard exposure route and behaves as an AF. The client obtains an OAuth2 token from the NRF through the SCP using a client-credentials assertion: an RS384-signed JWT that carries its certificate chain in the \texttt{x5c} header, sent over mutual TLS~\cite{ts29510,ts33501}. It then sends \texttt{POST /naf-control/v1/ue-id} through the SCP to the operator's trusted AF, which resolves the address through the NEF and the BSF's \texttt{pcfBindings} resource. The client never registers with the NRF as a network function.

The PFCP listener remains in use for release events, and a feed derived from the SMF log covers the first seconds after attach. Each binding records the source that produced it. Because the SMF reuses addresses, the client re-queries the core for every binding every 15\,s and drops a binding after two consecutive authoritative ``no session'' answers. Addresses outside the UE pool or inside the core's container network are rejected. The backend looks up only the UE-side address of each flow and discards flows with no binding. This fail-closed rule costs coverage on the first packets of a session; in return, every alert names a subscriber. At ingest, IMSIs are replaced by an HMAC-SHA256 pseudonym under a deployment salt, and only the pseudonym appears in logs, tickets, and language-model prompts.
\section{Detection}
\label{sec:detect}
A single attack-or-not classifier recognizes only attacks it was trained on and cannot tell that a subscriber is behaving unlike itself, so \sysname{} asks four narrower questions of the metadata that encryption leaves behind.

\emph{Stage 1: application identification.} A gradient-boosted tree classifier (XGBoost) maps 45 flow statistics (the 20 flow features plus size and timing aggregates) to eight classes: video, web, VoIP, IoT telemetry, file transfer, C2 beacon, port scan, and DDoS. It was trained on 3.0 million flows from six public captures~\cite{cesnet,cicids,ctu13,hikari,iot23,strato}, split by capture group so that no capture contributes to both training and test data. Each class probability is calibrated with isotonic regression, and the classifier answers \texttt{unknown} when its top probability is below 0.6.

\emph{Stage 2: anomaly detection and family.} Bagged denoising autoencoders and an ECOD outlier detector are trained on benign flows only. Inputs are robust-scaled on their 5th--95th percentile range, and each member's score is normalized by its 99.5th percentile on held-out benign flows. The anomaly score is the median, across members, of the mean of the three largest per-feature residuals, so no single feature with a wide benign spread can trigger an alert on its own. The threshold is the 99.5th percentile of held-out benign scores from three captures, and flows with fewer than three packets are returned as unscorable. When a flow exceeds the threshold, a calibrated XGBoost model names the family, and it returns \texttt{normal} when its confidence is low.

\emph{Stage 3: per-subscriber behavioral baseline.} Time is divided into windows of 60 or 300\,s, and the last 288 windows of each IMSI are kept. Each window records eight statistics: bytes, packets, distinct destinations, distinct ports, sessions, hour of day, and the fractions of flows that Stage~1 labeled video and Stage~2 labeled malicious. Each statistic $x$ is scored against the subscriber's history $H$ as
\begin{equation}
z=\frac{\log(1+x)-\operatorname{med}_H\log(1+x)}{1.4826\,\operatorname{MAD}_H+\epsilon},
\end{equation}
and the largest $z$ maps to a risk in $[0,100]$, linear up to $z=2.5$ (risk 50) and logarithmic above. A block-level risk requires three consecutive anomalous windows. Subscribers with fewer than 20 windows are scored against the population, and windows with $z>9$ are quarantined rather than learned, so an attack does not become part of the profile. Independently of history, a subscriber that touches at least 25 distinct service ports (below 32768) in its current window has those flows labeled as a port scan.

\emph{Stage 4: threat labeling and beacons.} Every label maps to a MITRE ATT\&CK~\cite{mitre} technique, for example port scan to T1046 and C2 beacon to T1071.001. Beacons are invisible in a single flow, so Stage~4 keeps recent connection times per (source, destination, port) and scores their regularity. A beacon requires a coefficient of variation of the gaps of at most 0.40, small and regular payloads (at most 400\,B), and at least four gaps. Destinations contacted by more than five sources, and ports that are periodic by design (DNS, NTP, MQTT, mDNS), are excluded.

\emph{Fusion:} A LightGBM meta-learner reads 47 inputs (the stage probabilities and scores, history length, destination popularity, and flow context) and raises an alert when its calibrated probability crosses a threshold. It was trained on out-of-fold stage outputs from 19,844 labeled flows of our development testbed (Section~\ref{sec:setup}). Because a per-flow learner scores a single probe of a scan, or a single beacon connection, as benign, its decision is OR-ed with a gated rule layer. A Stage~1 attack label counts only if Stage~2 also finds the flow anomalous; Stage~3 risk drives a label only after 20 windows of history; and the fan-out and beacon rules fire on their own. Alerts are grouped into incidents by (IMSI, family, 10-minute window).

\section{Policy-Bounded ReAct Agent}
\label{sec:agent}
Triage (read the alert, check history, find the playbook, decide) is repetitive, and a language model does it well while explaining its reasoning. We did not want a model with unsupervised access to \texttt{iptables}, so the agent only proposes actions, and a policy object outside the model decides whether they may run.

The agent follows ReAct~\cite{react}: reason, call a tool, read the result, repeat. It has 16 typed tools. Eleven only read: the alert, subscriber history, related alerts, the current binding, open tickets, Prometheus metrics, MITRE descriptions, a TF-IDF search over playbooks and past reports, and the verdict of the last run on the same IMSI. Three write low-risk records (watchlist, ticket, detection rule), and two act on the network (\texttt{throttle\_at\_upf}, \texttt{block\_at\_upf}). Every run ends in a fixed verdict schema (true positive, false positive, or needs a human), with a confidence, an ATT\&CK kill chain, and recommended actions. A chain of five model providers ends in a local model and then a rule-based planner, so every alert receives a verdict.

Every tool call passes the policy gate. A run is limited to 8 steps, 60\,s, and 2 writes. A throttle requires a high-severity alert and a model confidence of at least 0.80, and a block requires a critical alert and at least 0.90. A per-IMSI cooldown of 120\,s prevents two runs from racing, and the core subnet, the UPF, and the IMS DNN can never be blocked. In \emph{observe} mode, proposed writes are only logged; in \emph{assist} mode, they become proposals that an operator approves; in \emph{autonomous} mode, they run if they pass every other check. The backend also compares a run's recommended actions with the tools it actually called, and sends any recommended but uncalled block or throttle through the same gate.

\emph{Securing the agent:} The agent reads data the monitored device influences, such as ports, timing, and TLS fields, so a malicious device could plant text intended for the model~\cite{greshake}. The gate is our defense. Alert severity is computed by the detectors, not by the model, so injected text cannot raise a severity, widen the budgets, or reach a protected range. 
Injected text could still persuade the model to under-react. We treat this suppression as a residual risk and keep every verdict in a ticket for human review. The probe is the only privileged component. Its enforcement endpoint requires a shared secret and accepts only the two whitelisted actions.

\emph{Enforcement and verification:} Each block or throttle is first requested from the PCF through \texttt{Npcf\_PolicyAuthorization}~\cite{ts29514}, and the probe also applies it on the UPF. A block inserts drop rules at the head of the \texttt{FORWARD} chain; a throttle attaches a \texttt{clsact} qdisc with \texttt{u32} filters that police the address to 256\,kbit/s. Every 5\,s, a reconciler moves the rule if the blocked IMSI re-attaches under a new address. A verifier then watches for 30\,s and marks the action verified only if no flow from the address appears.

\section{Experimental Setup}
\label{sec:setup}
\emph{Development platform:} We built \sysname{} on free5GC~v3.3 with UERANSIM~\cite{ueransim} UEs on an 8-vCPU, 16\,GB virtual machine. That platform shaped the design (Section~\ref{sec:attrib}) and supplied the labeled flows on which the fusion meta-learner was trained. No result in this paper comes from it.

\emph{Deployment:} All results come from \labcore{}, with an srsRAN gNB and two commercial Android handsets carrying lab SIMs. The core enforces mutual TLS and OAuth2 on every service-based interface (SBI) call. \sysname{} runs as containers on the core's host (Xeon D-2786NTE, 36 threads, 125\,GiB RAM, no GPU), and all inference runs on CPU. The deployed build uses the models and fusion of Section~\ref{sec:detect}.

\emph{Data:} The backend logs every attributed flow with its features, packet sequence, and pseudonymous IMSI. We collected these logs for 27 days between 8~September and 28~October 2026: 298,751 flows from the two handsets. Ground truth comes from two sources. First, the handsets ran nmap-style TCP sweeps over the radio against a host on the lab network, each touching up to 1,027 ports; every flow from a handset to that host on a day it swept at least 100 ports is labeled a port scan. Second, 950 attack-shaped flows of the four families (flood, port scan, beacon, brute force) were injected into the live pipeline under a live UE address, marked by their flow identifiers. Every other handset flow is labeled benign. Until 17~October the probe used a tshark-based capture path that often logged a flow in the reverse direction, so we measure benign traffic only on the final configuration: the native meter and the final build, from 17~October 21:42 to 28~October 10:15 UTC (10.5 days). That window holds 115,908 flows: 104,257 benign, 11,619 from eight real scans, and 32 injected.

\emph{Replay:} The build on the lab core changed over the seven weeks, so its stored labels mix versions. We therefore replayed every logged flow, in capture order, through the final build: the same code and model files as the lab container (checked by hash) and the same decision path as its backend, with stateful stages carried across each day. The agent results come from the live system's own records.

\emph{Metrics:} Benign flows outnumber attacks about 9 to 1 in the final window, so we report recall, false-positive rate (FPR) on benign flows, and the number of alert incidents an operator would read, rather than accuracy.
\section{Results}
\label{sec:results}

\subsection{Attribution on a production-style core}

In an earlier measurement on the lab core, the AF client made 9,840 address lookups, and 9,531 (96.9\%) returned an IMSI through the NEF and BSF. Over the probe's 10.6 days in service in the final configuration, it sent 120,248 flows, and 115,892 (96.4\%) were attributed to an IMSI and scored; the remaining 3.6\% were dropped by the fail-closed rule. During that window, the AF client could not reach the SCP (\texttt{no route to host}), so the SMF-log feed and PFCP listener carried attribution. This is the redundancy that Section~\ref{sec:attrib} describes. Mandatory attribution also exposed a bug that a fail-open design would have hidden: when lookups were seeded from both ends of a flow, a UE-to-UE attack was reported under the victim's IMSI.

\subsection{Data collection}

\begin{figure}[!htb]
\centering
\begin{tikzpicture}
\begin{axis}[
  width=\columnwidth, height=3.2cm,
  xmode=log, xmin=3, xmax=1000, ymin=-5, ymax=105,
  xlabel={Offered packet rate (kpps, log scale)},
  ylabel={Packets lost (\%)},
  label style={font=\footnotesize}, tick label style={font=\scriptsize},
  legend style={at={(0.03,0.6)}, anchor=west, font=\scriptsize, draw=none, fill=white},
  grid=both, grid style={gray!25},
]
\addplot[only marks, mark=square*, mark size=1.6pt, red!70!black] coordinates {
  (44.940,60.26) (90.158,83.42) (184.743,92.24) (514.567,97.03) (564.697,97.68)
  (203.151,92.65) (533.579,97.28) (597.501,97.57)
  (5.557,0.03) (27.354,60.07) (54.736,82.65)};
\addplot[only marks, mark=o, mark size=1.8pt, thick, blue!70!black] coordinates {
  (44.748,0.0) (89.857,0.0) (201.098,0.0) (451.400,0.0) (454.569,0.0)
  (225.892,0.0) (511.005,0.0) (504.598,0.0)
  (6.358,0.01) (28.046,0.0) (55.244,0.0)};
\legend{tshark pipeline, \sysname{} meter}
\end{axis}
\end{tikzpicture}
\caption{Packet loss against offered packet rate for all eleven benchmark cases on the lab host. The tshark pipeline's loss follows the packet rate, not the bit rate.}
\label{fig:loss}
\end{figure}
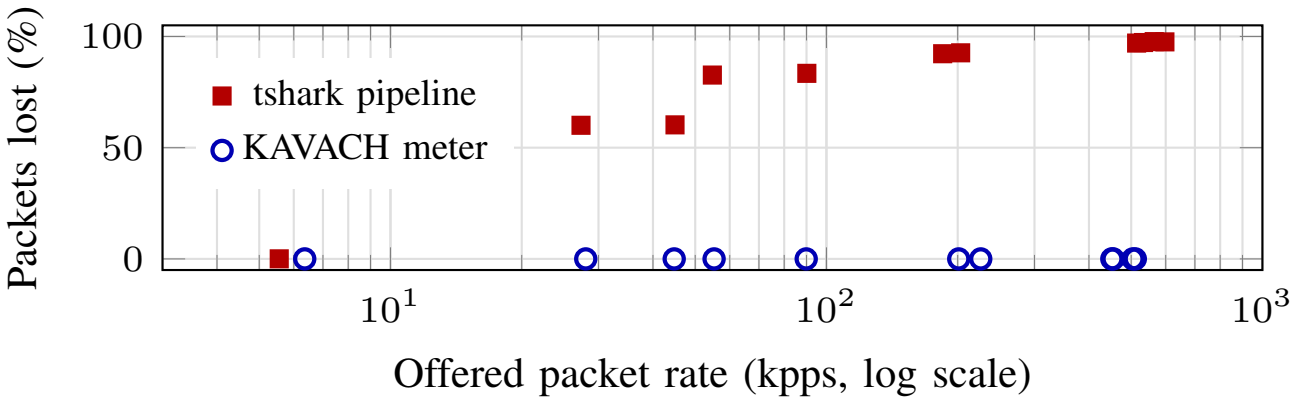

We ran the unmodified probe image in the namespace of an iperf3 server on the lab host, with probe and generators pinned to disjoint cores, for 20\,s per case. Loss is the share of packets counted on the interface that never reached a flow record. As a baseline, we ran the approach of our earlier probe: tshark field output parsed in Python. Fig.~\ref{fig:loss} plots all eleven cases (one run each).

The meter lost no measurable traffic, with no kernel ring drops, up to 511\,kpps of 128-byte UDP (worst case 0.01\%, TCP at 1\,Gb/s), whereas the tshark pipeline lost 60--98\% of packets at every rate above 27\,kpps. It used at most 6\% of one core and a constant 103\,MB of memory. Segmentation offload coalesced 10\,Gb/s of TCP into only 55\,kpps of large packets, and 1\,Gb/s into 5.6\,kpps, which is why TCP at 1\,Gb/s looked lossless even for tshark. In two cases the generators saturated first, so these figures are lower bounds. The tshark pipeline turned 10--18\,kpps into flow records regardless of offered load, and its resident memory grew to 9.0\,GB after ten days in service. In service on the lab UPF, the meter processed 12.1 million packets into 120,248 flows over 10.6 days, with no kernel drops and no failed records. The benchmark also exposed a silent loss in an early build. Bound to \texttt{ETH\_P\_IP}, the socket missed every frame the TUN device transmits, which on a UPF is all downlink traffic, and the kernel reported no drops. A regression test now records 100,000 of 100,000 transmitted packets.

\subsection{Detection on live traffic}

Table~\ref{tab:cm} gives the confusion matrix of the replayed pipeline: the final window, plus the injected flows of all 27 days. Table~\ref{tab:attacks} breaks the attacks down by source and by the stage that caught them.

\begin{table}[!htb]
\centering
\caption{Confusion matrix on Open5GS lab traffic}
\label{tab:cm}
\footnotesize
\renewcommand{\arraystretch}{1.2}
\setlength{\tabcolsep}{3.2pt}
\begin{tabular}{|l|r|r|r|r|r|}
\hline
\multirow{2}{*}{\textbf{True class (flows)}} & \multicolumn{5}{c|}{\textbf{Predicted class}} \\
\cline{2-6}
 & \textbf{Benign} & \textbf{Scan} & \textbf{Beacon} & \textbf{DDoS} & \textbf{Brute} \\
\hline
Benign (104,257)   & \textbf{103,293} & 657 & 176 & 131 & 0 \\
\hline
Port scan (12,339) & 707 & \textbf{11,632} & 0 & 0 & 0 \\
\hline
C2 beacon (198)    & 182 & 0 & \textbf{16} & 0 & 0 \\
\hline
DDoS (19)          & 0 & 0 & 0 & \textbf{19} & 0 \\
\hline
Brute force (13)   & 0 & 0 & 0 & 3 & \textbf{10} \\
\hline
\end{tabular}

\vspace{2pt}
\parbox{\columnwidth}{\scriptsize Benign: final window (10.5 days). Port scan: 11,619 flows from real handset scans plus 720 injected. Other attack rows: injected flows, all 27 days.}
\end{table}

\begin{table}[!htb]
\centering
\caption{Attack detection by source and the stage that fired}
\label{tab:attacks}
\footnotesize
\renewcommand{\arraystretch}{1.2}
\setlength{\tabcolsep}{3.2pt}
\begin{tabular}{|p{3.0cm}|r|r|p{1.8cm}|}
\hline
\textbf{Attack} & \textbf{Flows} & \textbf{Detected} & \textbf{Fired by} \\
\hline
Real handset scans (8 sweeps) & 11,619 & 96.4\% & fan-out rule \\
\hline
Sweeps with an alert & 8 & 8 of 8 & fan-out rule \\
\hline
Injected flood & 19 & 100\% & learned fusion \\
\hline
Injected brute force & 13 & 100\%$^\ast$ & learned fusion \\
\hline
Injected port scan & 720 & 60.3\% & fan-out rule \\
\hline
Injected C2 beacon & 198 & 8.1\%$^\dagger$ & Stage 4 \\
\hline
\end{tabular}

\vspace{2pt}
\parbox{\columnwidth}{\scriptsize $^\ast$10 named brute force, 3 named DDoS. $^\dagger$Injected beacon flows carry no capture timestamp, so the replay cannot reproduce their 2\,s spacing; this is a lower bound.}
\end{table}

\emph{Real scans:} The handsets' scans are the strongest test we have, because they crossed the radio, the real UPF, and the meter like any other traffic. The pipeline flagged 11,198 of their 11,619 flows (96.4\%), and every sweep raised an alert within its first 25 probes, at most 0.1\,s after the sweep began. Recall per sweep ranged from 0.90 to 0.98, and the missed flows are mostly the probes before the fan-out rule fires. Every scan flow carries at most two packets, below Stage~2's three-packet minimum, so the per-flow models could not see these scans. All of the detections came from the per-subscriber fan-out rule, which is the reason a per-subscriber stage exists. An operator would see them as 7 incidents.

\emph{Injected attacks:} The learned fusion layer caught every injected flood and brute-force flow. Single-flow scan probes were caught only once a burst passed the fan-out threshold (60.3\%). Beacons were the weakest case: 16 of 198 flows, a lower bound for the reason given in Table~\ref{tab:attacks}.

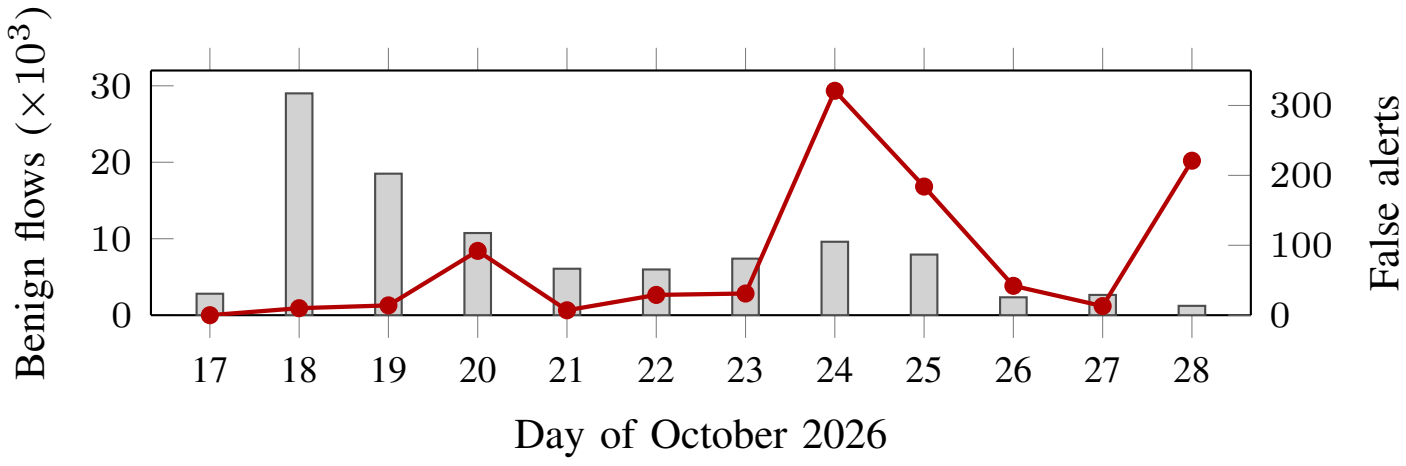
\begin{figure}[!htb]
\centering
\begin{tikzpicture}
\begin{axis}[
  width=\columnwidth, height=3.2cm, ybar, bar width=5pt,
  ymin=0, ymax=32, axis y line*=left,
  symbolic x coords={17,18,19,20,21,22,23,24,25,26,27,28}, xtick=data,
  xlabel={Day of October 2026}, ylabel={Benign flows ($\times10^3$)},
  label style={font=\footnotesize}, tick label style={font=\scriptsize},
  enlarge x limits=0.06,
]
\addplot[fill=gray!35, draw=gray!60!black] coordinates {
  (17,2.806) (18,29.010) (19,18.507) (20,10.744) (21,6.075) (22,5.978)
  (23,7.394) (24,9.604) (25,7.927) (26,2.339) (27,2.651) (28,1.222)};
\end{axis}
\begin{axis}[
  width=\columnwidth, height=3.2cm,
  ymin=0, ymax=350, axis y line*=right, axis x line=none,
  symbolic x coords={17,18,19,20,21,22,23,24,25,26,27,28},
  ylabel={False alerts}, label style={font=\footnotesize}, tick label style={font=\scriptsize},
  enlarge x limits=0.06,
]
\addplot[red!70!black, thick, mark=*, mark size=1.3pt] coordinates {
  (17,0) (18,10) (19,14) (20,92) (21,7) (22,29)
  (23,31) (24,321) (25,184) (26,42) (27,13) (28,221)};
\end{axis}
\end{tikzpicture}
\caption{Benign handset flows (bars) and false alerts (line) per day in the final window. The first and last days are partial. False alerts do not track volume.}
\label{fig:daily}
\end{figure}

\emph{False positives:} Of 104,257 benign handset flows, 964 raised an alert (FPR 0.92\%), and they group into 111 incidents over 10.5 days, about five per subscriber per day. Fig.~\ref{fig:daily} shows how they vary by day. The fan-out rule produced 657 of them (68\%), on ordinary traffic in which the phone opened many connections at once; on the two worst days, most went to Google services and to Netflix caches over port 443. Beacon scoring produced 152, the baseline's volume rule 130, Stage~1 15, and the learned layer 10. The rule that catches every real scan is thus also the main source of false alerts, and its 25-port threshold is the obvious next thing to tune per deployment.

\emph{Cost:} The replay ran at a median of 14.3\,ms per flow (95th percentile 18.5\,ms, 99th 22.4\,ms) on one core of a 12-vCPU development VM, about 70 flows/s per core. The lab's average load in the final window was 0.13 flows/s, so a single core has two orders of magnitude of headroom at this scale.

\subsection{Agent and enforcement in operation}

Over the seven weeks, the agent completed 888 investigations, 886 of them triggered automatically by high or critical alerts (Table~\ref{tab:agent}). It returned \texttt{needs\_human} in 79\% of observe-mode runs and in 48\% of autonomous runs, where a false verdict could cut off a subscriber. In assist mode it more often returned a verdict, which an operator then reviewed. The hosted model's median run took 31.5\,s (90th percentile 58.1\,s). When it was unavailable or rate-limited, the rule-based planner finished a run in 0.8\,s (median) and handled 40\% of runs, so no alert went without a verdict. The local 3B model took 72\,s per run on CPU.

\begin{table}[!htb]
\centering
\caption{Agent verdicts in seven weeks of operation on the lab core}
\label{tab:agent}
\footnotesize
\renewcommand{\arraystretch}{1.2}
\setlength{\tabcolsep}{4pt}
\begin{tabular}{|l|r|r|r|r|}
\hline
\textbf{Mode} & \textbf{Runs} & \textbf{True pos.} & \textbf{False pos.} & \textbf{Needs human} \\
\hline
Observe    & 140 & 19  & 11 & 110 \\
\hline
Assist     & 613 & 489 & 37 & 87 \\
\hline
Autonomous & 135 & 65  & 5  & 65 \\
\hline
\textbf{Total} & \textbf{888} & \textbf{573} & \textbf{53} & \textbf{262} \\
\hline
\end{tabular}
\end{table}

The system applied 61 blocks and 67 throttles on the UPF through \texttt{iptables} and \texttt{tc}. The verifier confirmed 50 of the 61 blocks (82\%): no flow left the blocked address during its 30\,s window. For the other 11, between 1 and 43 flows still left the address in that window, so they were marked failed and left for a human. Each \texttt{Npcf} request passed the SCP, and the PCF validated the token and the client assertion. It then answered HTTP~403 \texttt{No PCC Rule in DB} to all 13 requests we recorded, because this build serves policy only from provisioned rules. Every enforcement that took effect therefore went through the probe. The client always tries the standard path first, so a provisioned rule would be used without a code change.

\section{Conclusion}
\sysname{} inspects the user plane of a private 5G network without changing the core, and we evaluated it on an Open5GS-derived core with commercial handsets rather than a simulator. Attribution named the subscriber for 96.4\% of the flows the probe saw. Real port scans launched from the handsets were caught in every case, within the first 25 probes, at a false-positive rate of 0.92\% on ordinary handset traffic. The per-subscriber fan-out rule, which caught those scans, is also the largest source of false alerts. The native meter sustained at least 511\,kpps without loss on the lab host. The agent completed 888 investigations with enforcement held outside the model, and the verifier confirmed 82\% of its blocks. Next, we will add independent attack traffic beyond scans, an external detection baseline, more subscribers, and line-rate tests on physical hardware. Code and evaluation scripts will be released upon publication.

\bstctlcite{IEEEexample:BSTcontrol}
\bibliographystyle{IEEEtran}
{\footnotesize\bibliography{references}}

\end{document}